# Stability and low radiation of mid-frequency discrete breathers in a Fermi-Pasta-Ulam chain.

A. Shelkan[1], M. Klopov[2], V. Hizhnyakov[1]

[1]*Institute of Physics, University of Tartu, Ravila 14c, 50411 Tartu, Estonia*
[2]*Department of Physics, Tallinn University of Technology, Ehitajate 5, 19086 Tallinn, Estonia*
*slkn5@hotmail.com*

**Abstract.**

We consider the conditions for stability and weak radiation of discrete breathers in monatomic chains with nonlinear nearest-neighbor interatomic potentials. It was found that while cubic anharmonicity of interatomic potentials significantly reduces the stability of high-frequency strongly localized breathers, mid-frequency breathers remain stable and practically non-radiative for a long time. Similar stability conditions were also found in bcc metals.

## • Introduction.

Previous analytical studies and molecular dynamics (MD) simulations have shown that local vibrational excitations can exist in ideal nonlinear (anharmonic) atomic lattices. The reason is that, in the region of vibration, the contribution of the anharmonic terms of the lattice interatomic potential to the effective harmonic interatomic force constants depends on the vibration amplitude. The frequency of a local vibration depends on these effective force constants and, therefore, also on its amplitude (just as the effective force constant and, consequently, the frequency of an anharmonic oscillator depend on its amplitude.). For certain values of the lattice interatomic potential parameters, the vibration frequency may lie outside the spectrum of small-amplitude spatially extended harmonic states (i.e. outside the bounded linear phonon spectrum of a discrete lattice). In an infinite anharmonic lattice, a finite-energy vibration with a frequency outside the spectrum of small-amplitude spatially extended states may remain non-extended and localized in the region where it modifies the effective force constants. I.e., a local vibration acts as a dynamical impurity in an anharmonic lattice: it creates a time-dependent force-constant defect around itself and localizes on this defect. Such self-localized excitations can be almost time-periodic, stable, and non-radiative. They are called intrinsic localized modes (ILMs) or discrete breathers (DBs). [1,2].

In practice, physical excitations rarely coincide with the exact breather shape. The difference between the arbitrary initial conditions leading to the formation of a DB and the initial conditions of an exact periodic DB solution can be viewed as an initial perturbation of the DB. Part of this perturbation is radiated away during DB formation, while another part excites small-amplitude vibrational modes that are also localized in the region where the effective force constants are modified by the DB. These modes can be viewed as internal perturbation modes of the DB, since their excitation leads to deviations from exact periodic motion of the DB, resulting in a perturbed DB state. The perturbations induce a quasiperiodic change in the amplitude, shape (which is similar to breathing), and frequency of the DB, as well as oscillation of the position of the DB center of energy or propagation of the DB along the chain.

Nonlinear interaction of the DB periodic mode with its internal perturbation modes induces resonances with small-amplitude extended phonon states that leads to the slow (compared to the DB period) radiation of the phonons by the perturbed quasi-periodic DB. The stability of DBs was studied analytically and numerically for various DBs in different systems [3-6]. The linear stability analysis, i.e., the analysis of infinitesimal perturbations of a DB and their effects on its dynamics, is a powerful tool for predicting different types of instabilities of a given DB solution. Still, the details of the long-time dynamics of perturbed DBs remain unresolved. To study them, one has to return to the original nonlinear equations. [7].

We study the dependence of the radiation of perturbed high- and mid-frequency DBs in the monatomic chain on their frequencies and on the asymmetry of the chain’s interatomic potential using long-term MD simulation. We also consider long-living DBs in 3d bcc lattice with Fe and Nb embedded atom model (EAM) potential.

- **Molecular dynamics simulations of high-frequency discrete breathers in a monatomic chain.**

In our study we performed calculations of DBs in the monatomic chains with the following potential energy of the nearest neighbors:

$$V = \frac{1}{2} k_2 {x_n}^2 - \frac{1}{3} k_3 {x_n}^3 + \frac{1}{4} k_4 {x_n}^4$$

This corresponds to the standard $\alpha$-$\beta$ Fermi-Pasta-Ulam (FPU) model, with $k_3 = \alpha$ and $k_4 = \beta$. Here $x_n = u_n - u_{n-1}$ is the difference of the displacements of the particles $n$ and $n-1$ from their equilibrium sites (i.e. $x_n$ is the distortion of the length of the interatomic bond number $n$ from the unperturbed chain bond length value). We are using the displacement units, for which $k_2 = k_4 = 1$ and considering DBs with the mid and the high frequencies $(\omega_{\text{DB}} \geq 1.05\omega_m = 2.1)$. Here $\omega_m = 2$ is the top phonon frequency in the chain. In our calculations, we used the velocity Verlet and fourth-order Runge–Kutta methods with time steps $\Delta t \leq 0.001/\omega_m = 0.0005$. The MD calculations are performed in a chain with 100,000 atoms

In $\beta$-FPU chains (where $k_3 = 0$) even-parity bond-centered DBs are linearly stable against small even- and odd-parity perturbations, whereas odd-parity site-centered DBs are linearly unstable. [3-5]. The initial even-parity displacement pattern (… 0.00, -0.95, 0.95, 0.00…) generates high-frequency $(\omega_{\text{DB}} \approx 1.5\omega_m = 3)$ even-parity DB. The energy center of the DB is located at a midpoint 0.5 between two atoms 0 and 1, which are initially shifted in different directions ($u_0 = -0.95$; $u_1 = 0.95$) and continue to oscillate with the largest amplitude.The DB is highly localized – 99% of its energy is localized on 4 central atoms and 5 central interatomic bonds. Since our diatomic initial displacement pattern differs from the exact initial even parity displacement pattern for DB with frequency $\omega_{\text{DB}} \approx 3$, it generates a perturbed DB. In Fig. 1a we show the power spectrum of the perturbed DB. Even perturbation (*ep*) of the even DB, i.e. a perturbation mode of the same parity as a DB itself, causes the appearance of frequency $\omega_{ep} \approx 2.06$ in the spectrum of DB displacements in addition to $\omega_{\text{DB}}$.

The other frequencies in Fig. 1a are linear combinations of the DB and even perturbation mode frequencies $\omega_{DB} + (\omega_{DB} - \omega_{ep}) = 2\omega_{DB} - \omega_{ep}$ and $\omega_{DB} - 2(\omega_{DB} - \omega_{ep}) = 2\omega_{ep} - \omega_{DB}$. The last of them, with $\omega < \omega_m$, generates phonons and causes a small phonon emission of the perturbed DB. An even perturbation of an even DB causes the oscillation of the amplitude and frequency of a DB; it is a DB frequency perturbation mode (or a DB breathing mode). Due to this mode the frequency of the considered perturbed DB oscillates between 2.95 and 3.05.

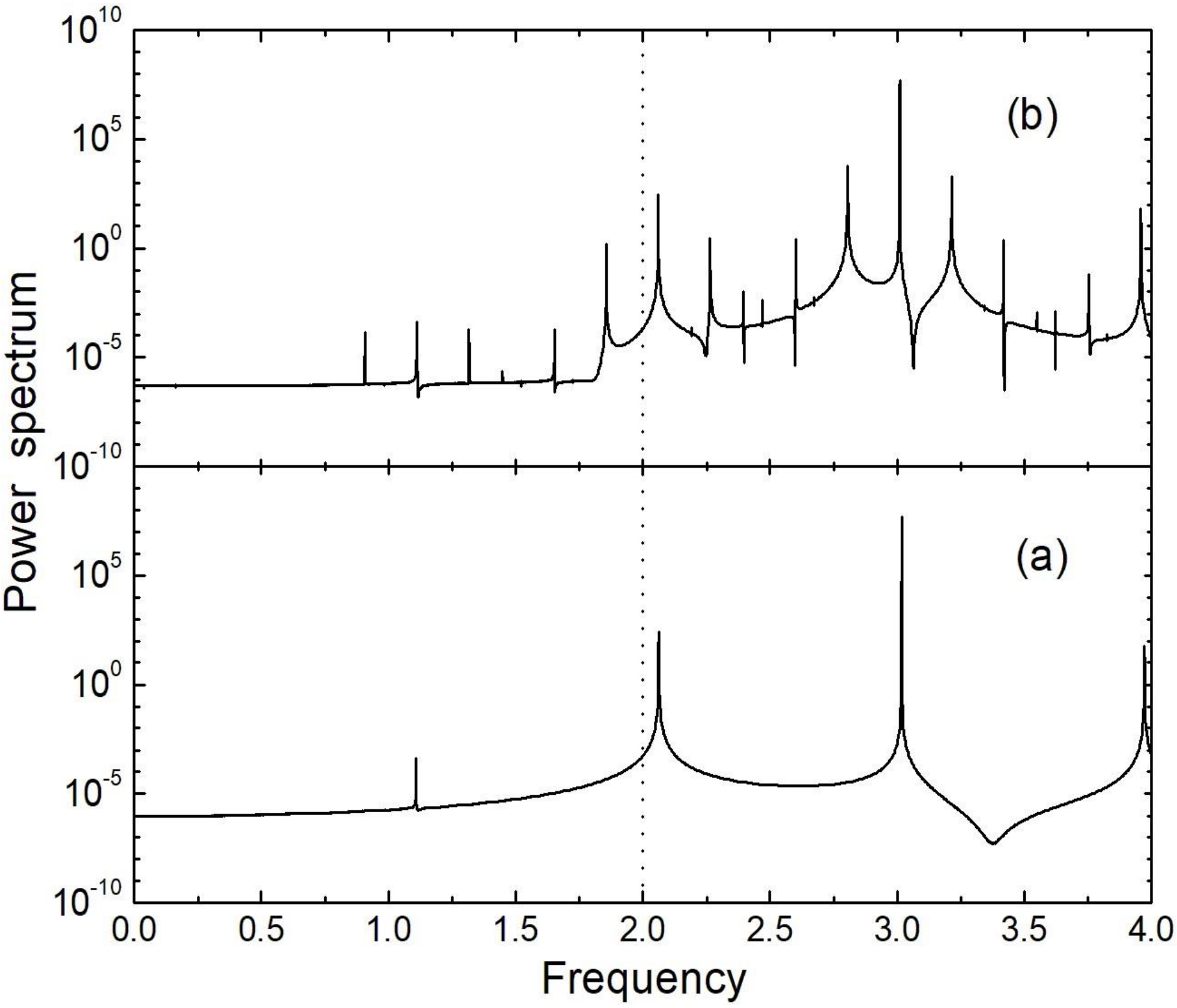

**Fig.1.** The power spectra of the DBs with the frequency $\omega_{DB} \approx 3$ generated in the $\beta$-FPU chain by initial displacement patterns (… 0.00, -0.95, 0.95, 0.00…) (a) and (… 0.00, 0.15, -1.00, 0.85, 0.00…) (b).

An arbitrary initial displacement for an even DB with a frequency 3 also generates an additional odd component. In the power spectra of the DBs generated by the initial displacements (… 0.00, -1.05, 0.85, 0.00…) or (… 0.00, 0.15, -1.00, 0.85, 0.00…), a new odd perturbation (*op*) mode with frequency $\omega_{op} \approx 2.8$ appears (see Fig 1b). An odd perturbation of an even DB, i.e. a perturbation mode of parity different from the parity of the DB itself, causes the oscillation of the energy center of a DB or the propagation of a DB along the chain; it is a DB coordinate perturbation mode. Due to the odd mode the energy center of the considered DB oscillates, i.e. moves back and forth between 0.45 and 0.55 around its coordinate mean value 0.5. All other small frequency peaks are linear combinations of the DB and even and odd perturbation mode frequencies. Modes with frequencies $\omega < \omega_m$ cause energy emission of the DB but after the shake off of the phonons at short times emission is small - perturbed DB with frequency 3 radiates only 0.01% of its energy between 50,000 and 250,000 oscillations.

- **High-frequency discrete breathers in a $\beta$-FPU chain with a symmetric interatomic potential ($k_3 = 0$).**

Exact periodic even DBs and infinitesimal even and odd perturbation modes, i.e. linear local modes (LLMs), induced by even DB in a $\beta$-FPU chain, their shape and frequensies were systematically considered in [8,9]. Small inaccuracies in the initial conditions of an even DB with frequency 3 induce odd ~ ($0.2a$, $-1.0a$, $0.8a$, $0.8a$, $-1.0a$, $0.2a$) and even ~ ($0.8a$, $-1.0a$, $-0.3a$, $0.3a$, $1.0a$, $-0.8a$) perturbation modes where $a$ is the perturbation amplitude ($a << 1$). These perturbation modes are orthogonal (or very close to orthogonal) to the DB. The odd perturbation mode is centered mainly on the central atoms of the even DB and on their first neighbors, The even perturbation mode is centered mainly on the first and second neighbors of the central atoms of the even DB, it is less localized than the even DB and the odd perturbation mode of the even DB and its frequency is closer to the maximum phonon frequency than the frequencies of the DB and the odd perturbation mode of the DB.

Since the amplitude of the infinitesimal perturbation modes is very small, DB and these modes don’t generate (or generate very small) modes in phonon spectrum, and such perturbed DB is very stable. In fig. 2a we see the power spectrum of an exact even DB with a frequency 3 perturbed by even and odd perturbation modes with an amplitude $a = 0.0005$ (~0.05% of DB amplitude) after ~15,000 oscillations. This DB is stable – it doesn’t radiate (or radiates less than 0.0001%) energy during 50,000 oscilations.

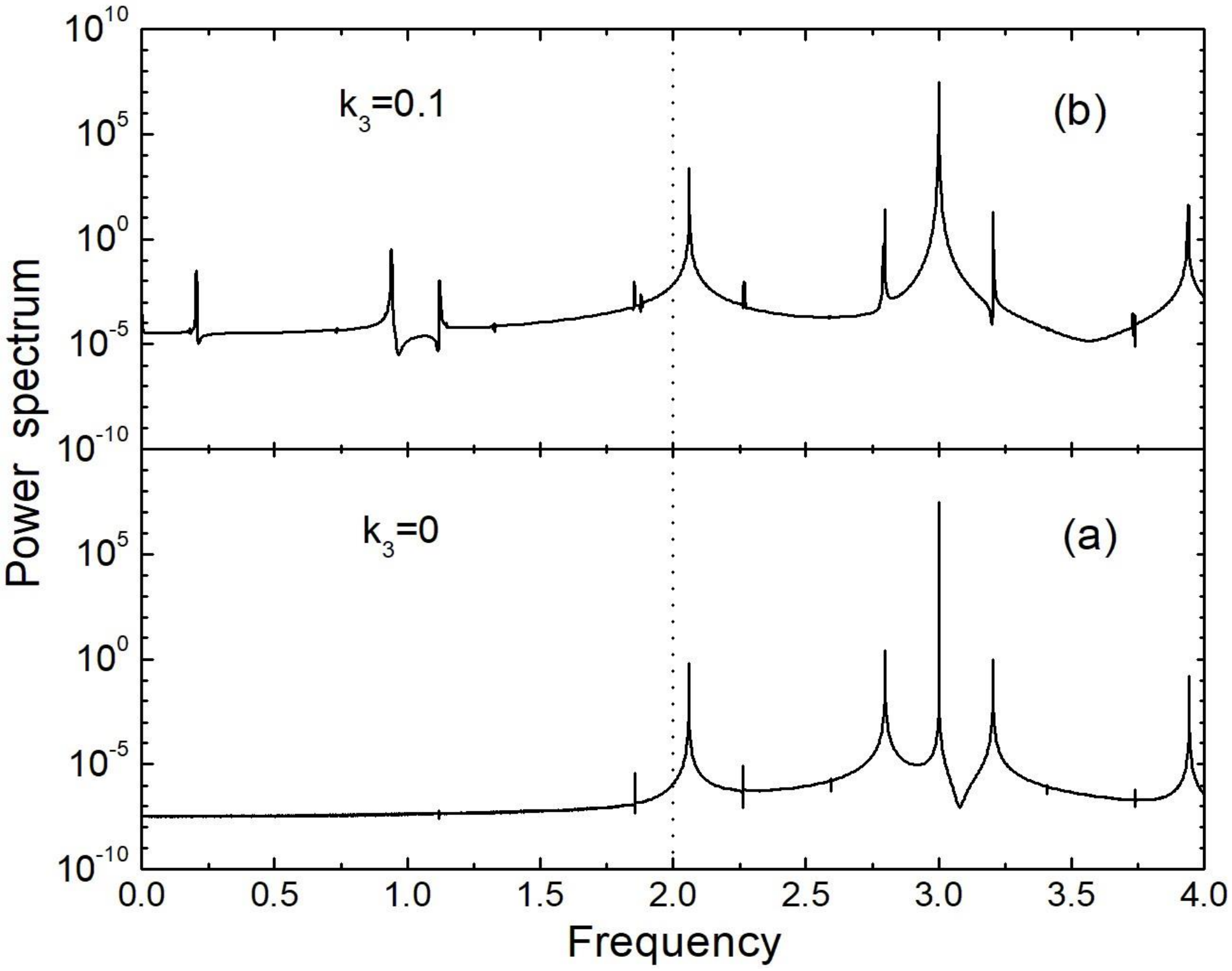

**Fig. 2.** The power spectra of even DBs with the initial frequency $\omega_{DB} \approx 3$ perturbed by small even and odd perturbations in the $\beta$-FPU chain with $k_3$ =0.0 (a) and in the $\alpha$-$\beta$ FPU chain with $k_3$ =0.1 (b) measured after ~15,000 oscillations of the DB.

- **High-frequency discrete breathers in an $\alpha$-$\beta$ FPU chain with a weakly asymmetric interatomic potential ($k_3 = 0.1$).**

Numerical simulations show that in an $\alpha$-$\beta$ FPU chain (where $k_3 \neq 0$ in Eq. (1) and the interatomic potential is asymmetric, i.e., $V(-x) \neq V(x)$ ) the stability of DBs is significantly reduced (see also [5]). In fig. 2b we see the power spectrum of an exact even DB with a frequency 3 perturbed by even and odd perturbation modes with an amplitude $a = 0.0005$ in the $\alpha$-$\beta$ FPU chain with small $k_3 = 0.1$ after ~15,000 DB oscillations. The initial infinitesimal perturbation of the DB is the same as in the $\beta$-FPU chain, the frequencies of weakly perturbed DBs in the $\beta$- and $\alpha$-$\beta$ FPU chains oscillate between 3.0 and 3.002 and the energy centers of the DBs oscillate between 0.499 and 0.501.

But in the spectrum of the DB in the $\alpha$-$\beta$ FPU chain, new linear combinations of the DB and even and odd perturbation modes $\omega_{\mathrm{DB}} - \omega_{ep} \approx 0.94$ and $\omega_{\mathrm{DB}} - \omega_{op} \approx 0.2$ appear (both modes appear in the phonon spectrum of the chain). In addition, the amplitudes of initially small linear perturbation modes in the $\alpha$-$\beta$ FPU chain, particularly the amplitude of the frequency perturbation mode, increase over time – after ~15,000 oscillations the frequency of the DB oscillates between 2.95 and 3.05 and the energy center of the DB oscillates between 0.498 and 0.502.

The asymmetry of the interatomic potential, the growth of the perturbation modes of the DB and the appearance of new combinations of the DB and its perturbation modes in the phonon band cause a significant decrease in frequency and energy of the DB in the $\alpha$-$\beta$ FPU chain. The energy of the DB under consideration decreases by ~10% after 50,000 DB oscillations (see Fig.3).

The rate of decrease of frequency (Fig. 3a) and energy (Fig. 3b) of an even DB in the $\alpha$-$\beta$ FPU chain increases with the growth of the DB frequency modulation. Numerous other calculations also show that the even DB loses energy primarily due to the modulation of its frequency, i.e. due to its even perturbation mode.

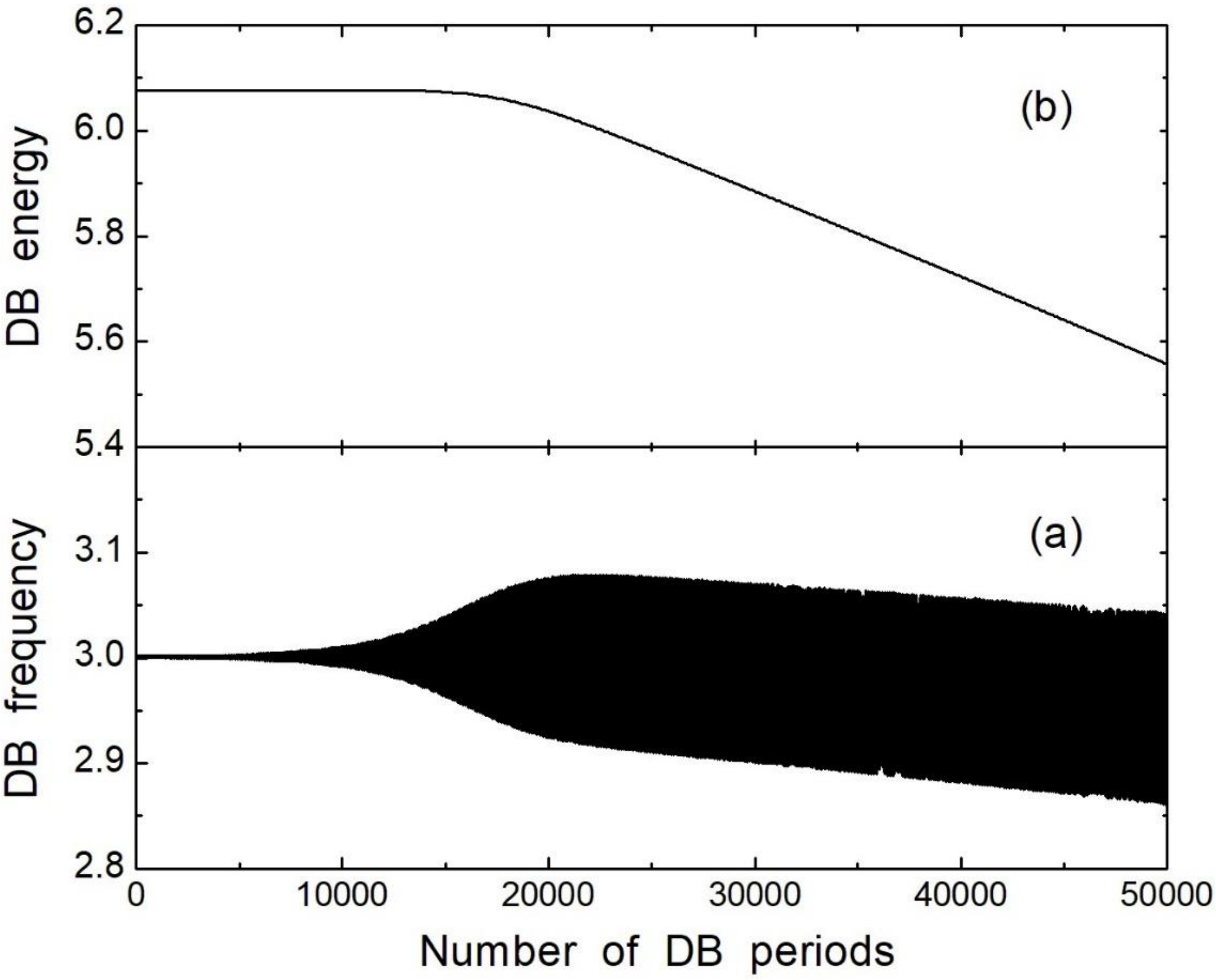

**Fig. 3.** Time dependence of the frequency (a) and energy (b) of the even DB with the initial frequency $\omega_{DB} \approx 3$ perturbed by small even and odd perturbations in the $\alpha$-$\beta$ FPU chain with $k_3 = 0.1$.

- **Mid-frequency discrete breathers in an $\alpha$-$\beta$ FPU chain with a weakly asymmetric interatomic potential ($k_3 = 0.1$).**

There are several possible scenarios for the evolution of a high-frequency DB in an $\alpha$-$\beta$ FPU chain. The decay rate of a gradually radiating high-frequency DB depends on a complex interplay between the symmetry, amplitudes, frequencies, and localization properties of the DB and its perturbation modes, which determine how different linear combinations of the DB and its perturbation modes resonate with and couple to the phonon spectrum. The DB and its perturbation modes may also resonate through linear combinations of their frequencies.

As the DB energy decreases, the DB frequency and the frequencies of the perturbation modes also decrease, and the frequency of the perturbation mode of the same parity as the DB approaches the upper limit of the phonon spectrum. In Fig. 4a we see the power spectrum of the perturbed even high-frequency DB with non-zero even and odd perturbation modes after ~10,000 DB oscillations. This DB was generated by the initial displacement pattern (…0.0, 0.3, -0.6, 0.5, -0.2, 0.0...) in the $\alpha$-$\beta$ FPU chain with $k_3 = 0.1$. After ~10,000 DB oscillations the DB has a frequency ~2.42, odd perturbation mode of the DB has a frequency ~2.37, even perturbation mode of the DB has a frequency ~2.001.

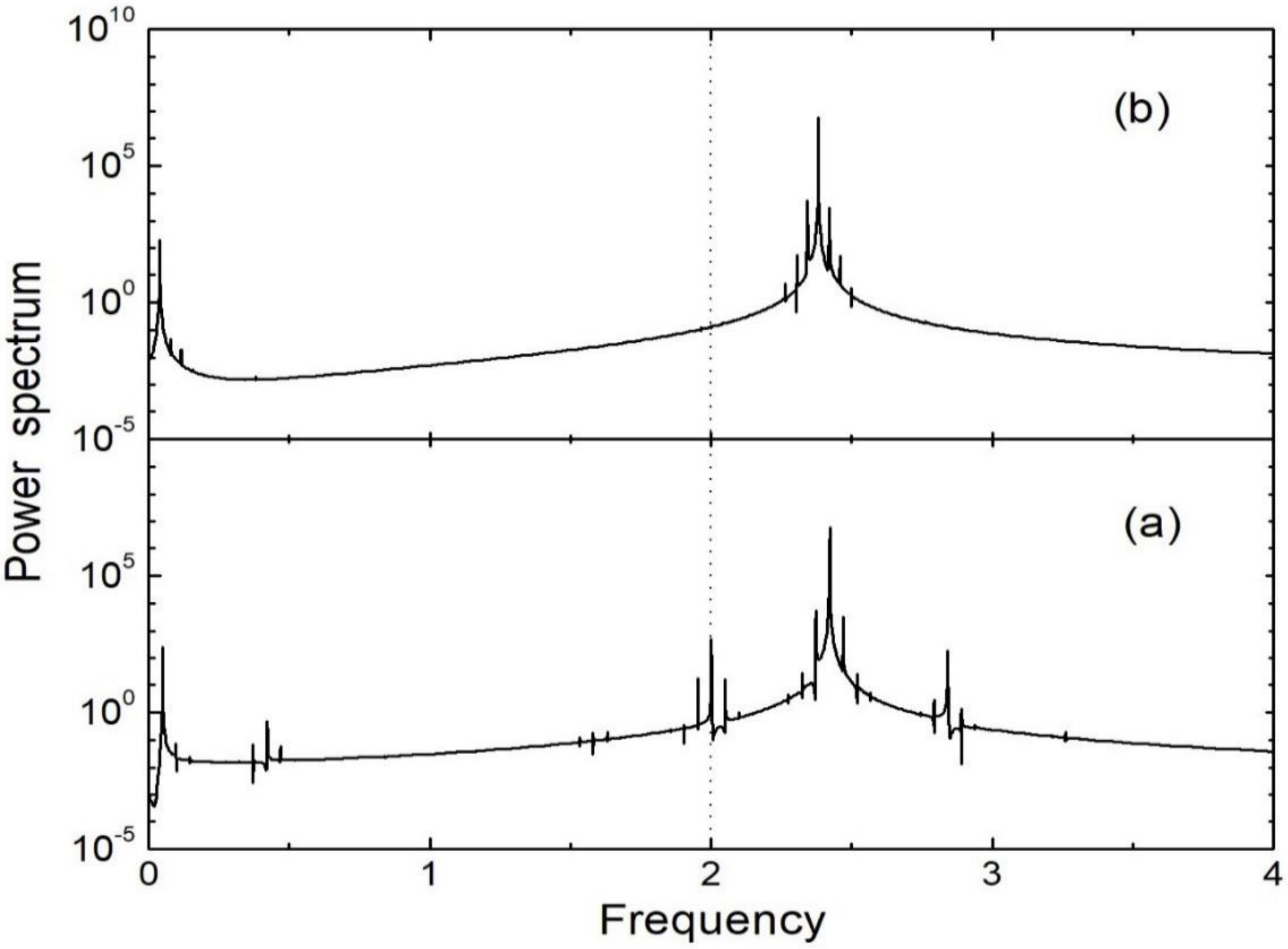

**Fig. 4.** The power spectra of the initially high-frequency even DB generated in the $\alpha$-$\beta$ FPU chain with $k_3 = 0.1$ by the initial displacement pattern (…0.0, 0.3, -0.6, 0.5, -0.2, 0.0...). After 10,000 oscillations, the DB still remains high-frequency (a), after 40,000 oscillations, the DB is already stable and mid-frequency (b).

Our calculations show that when the frequency of the perturbed and radiating initially high-frequency DB decreases to $\sim 2.3 \div 2.4$, the frequency of the perturbation mode of the same parity as the DB approaches the upper phonon frequency $\omega_m = 2.0$, the amplitude, the energy and the localization of this perturbation mode decrease significantly, its influence on the localized DB also decreases, and the behaviour of DB (we call it a mid-frequency single-perturbation-mode DB) becomes much more regular. Note that the DB itself remains quite strongly, or moderately, localized.

In Figure 4b, we see the power spectrum of the considered DB after ~40,000 DB oscillations. During this time, the original high-frequency even DB has been converted to a mid-frequency even DB with a frequency of ~2.38. Its even perturbation mode with a frequency ~2.0 and all modes associated with this perturbation mode were reduced by several orders of magnitude compared to the even-frequency perturbation mode of the original high-frequency DB shown in Fig. 4a, or disappeared completely.

Frequency modulation and energy radiation of mid-frequency DB are also decreased by several orders of magnitude compared to the frequency modulation and energy radiation of high-frequency DB. In Fig. 5 we see how the frequency and frequency modulation (Fig. 5a), as well as the energy (Fig. 5b) of the considered DB change over time. After ~22,000 DB periods, the DB frequency modulation, i.e. one of the two DB perturbation modes, the even perturbation mode, almost completely disappears and the high-frequency DB is transformed to a much more stable mid-frequency DB with almost constant frequency and energy.

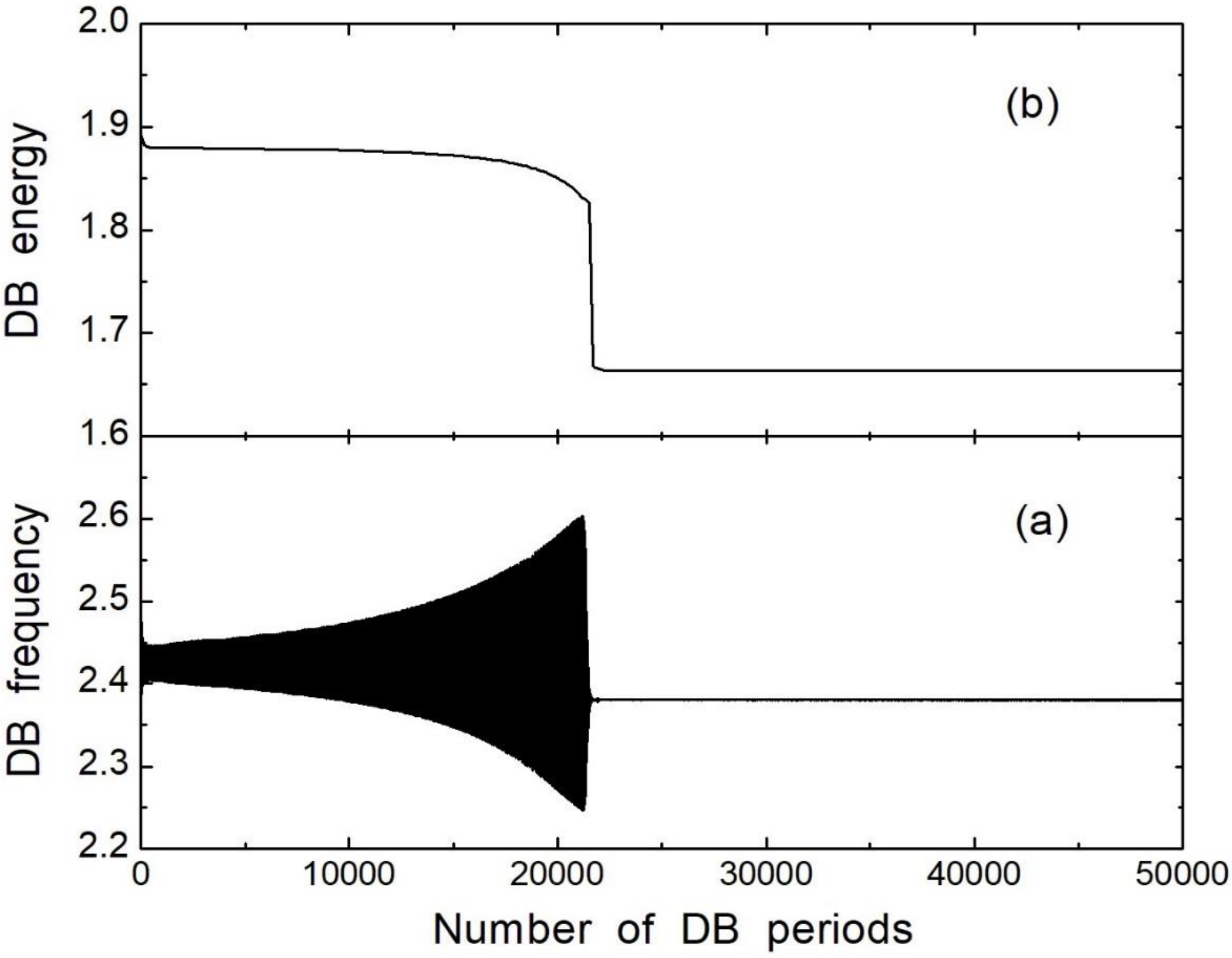

**Fig. 5.** Time dependence of the frequency (a) and energy (b) of the initially high-frequency even DB generated in the $\alpha$-$\beta$ FPU chain with $k_3 = 0.1$ by the initial displacement pattern (…0.0, 0.3, -0.6, 0.5, -0.2, 0.0...). After ~22,000 oscillations, the high-frequency DB is transformed into a stable mid-frequency one.

- **Mid-frequency discrete breathers in an $\alpha$-$\beta$ FPU chain with a strongly asymmetric interatomic potential ($k_3 = 0.5$).**

We also performed extensive numerical studies of DBs moving at low and high velocities in FPU chains with weak and strong interatomic potential asymmetry, up to the maximum asymmetry ($k_3 \approx 0.7$) for which mid-frequency DBs can still exist. For the chain with $k_2 = k_4 = 1$ and $k_3 = 0.5$, the radiation emitted by mid-frequency DB with a frequency of 2.3 is stronger than that emitted in the chain with $k_3 = 0.1$, considered above, but still remains very weak. As the DB gradually loses energy and its frequency decreases from 2.3 toward 2.2 and below, its radiation becomes even weaker. It is therefore difficult to follow its evolution and wait until its frequency reaches 2.1. A DB initially excited at a frequency 2.1 emits virtually no energy. Over 10,000,000 oscillation periods, a DB with a frequency of 2.1 travels across 60,000 lattice sites while losing only 0.0001% of its energy. Over the same number of oscillation periods, a DB with the same frequency but a much higher velocity travels across 3,000,000 lattice sites and loses 0.1% of its energy.

- **Stable DBs in 3d lattice.**

Stable low-radiation oscillations of DBs slightly above the maximum frequency of the phonon spectrum are also established in 3d lattices. In 3D-calculations, we use the embedded atom model [10] potentials. Our previous studies have shown that DBs can exist in Ni, Nb, Cu and Fe crystals [11,12]. Here we study the stability of DBs in bcc Nb and Fe clusters 50X50X50 and 100X100X100 with periodic and free boundary conditions. The energy emitted by DBs is gradually partially removed at the cluster boundaries.To excite the DB, we displace the atoms located in the (111) chain in the bcc lattice from their equilibrium positions in the (111) direction or close to (111). (-0.4, -0.8, -1.2, 1.2, 0.8, 0.4), (-0.25, -0.5, -1.0, 1.0, 0.5, 0.25), (-0.3, 0.3, -0.3, 0.3, -0.3, 0.3), (-0.4, 0.3, -0.3, 0.4) (angstroms, A) and many other initial displacement patterns were used to excite the even DB. We also add small odd perturbations to the initial even displacements.

Fig. 6 shows the change in the frequency (Fig. 6a) and amplitude (Fig. 6b) of the oscillations of the central bond of the DB generated in Nb by the initial displacement pattern (… 0.00, -0.75, 0.6, -0.65, 0.80, 0.00…) (A).The oscillation established after 200 DB periods remains stable for more than 20,000 periods, which is how long the calculations lasted. The frequency of stable DB is 5-10 % higher than the Nb highest phonon frequency.

The amplitude of oscillations of the central bond of a stable DB in Nb is 0.6–0.9 A. Stable oscillations of DB slightly above the maximum frequency of the phonon spectrum in 3d lattices are established faster than stable oscillations of the mid-frequency DB in 1d chains.

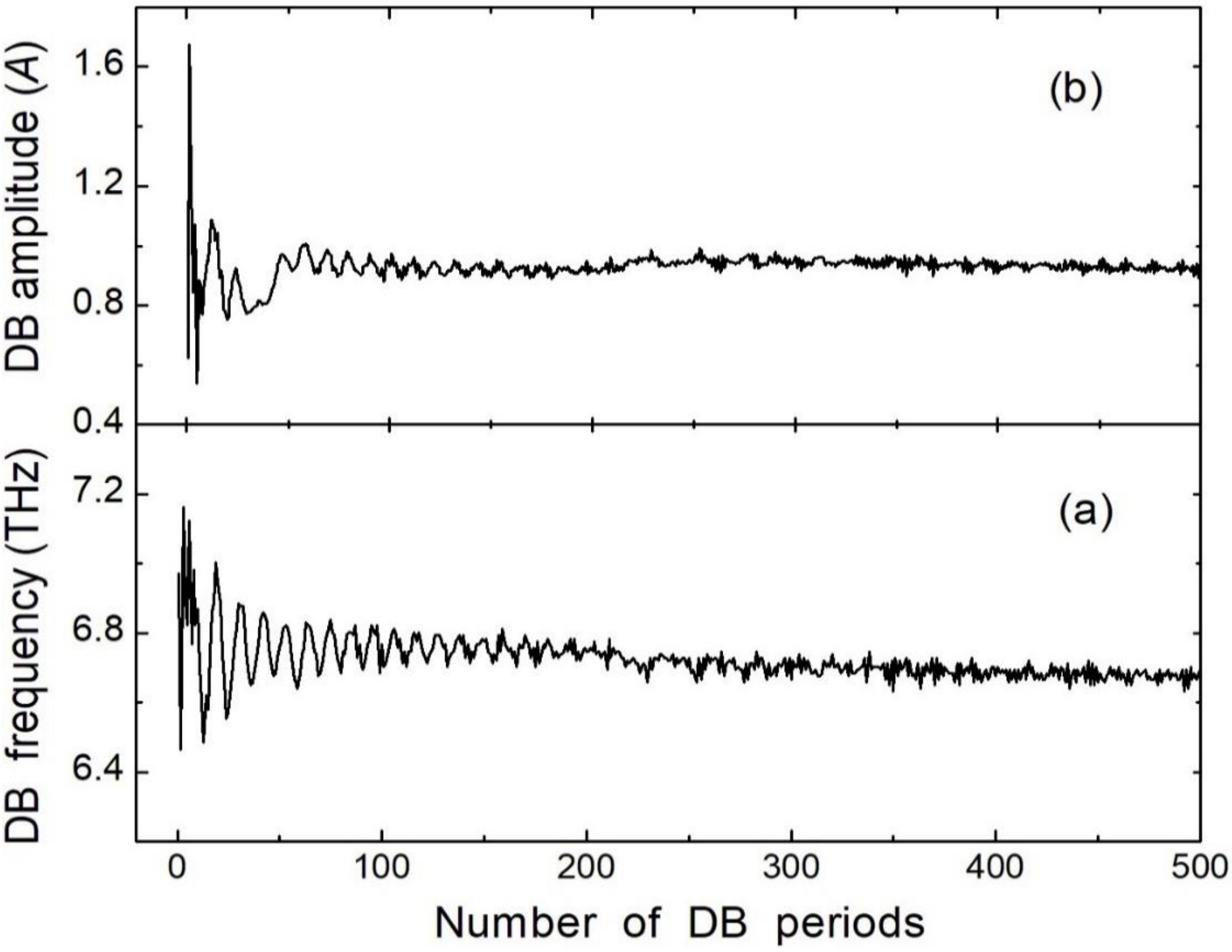

**Fig. 6.** Time dependence of the frequency (a) and amplitude (b) of the oscillations of the central bond of the DB generated in MD calculations of Nb by the initial displacement pattern (..., 0.00, -0.75, 0.60, -0.65, 0.80, 0.00, ...)

# • Conclusion

An even high-frequency strongly localized DB in a one-dimensional chain is generally accompanied by even and odd perturbation modes, which (primarily the even one) cause the emission of DB energy. In the process of MD calculations we observed how a decrease in the energy and frequency of the high-frequency DB leads to a decrease in the frequencies of its two perturbation modes. At a certain frequency of the even DB, the frequency of its even perturbation mode (which is lower than the frequencies of the DB and its odd perturbation mode), closely approaches the upper edge of the phonon spectrum. The even perturbation mode then reduces to a linear local mode, does not grow further and has practically no effect on the DB.

The radiation of such a mid-frequency single-perturbation-mode DB decreases sharply (by three or more orders of magnitude), and this DB becomes significantly more stable than a high-frequency DB, while remaining quite strongly localized. The frequency of the mid-frequency DB is 5-20 percent higher than the upper edge of the phonon spectrum.

We also observed a stable DB similar to the mid-frequency DB, with a frequency 5–10 percent higher than the upper edge of the phonon spectrum in MD calculations in three-dimensional Nb and Fe lattices.